\documentclass[english,prb,aps,twocolumn,10pt, superscriptaddress]{revtex4-2}

\usepackage{amsmath}
\usepackage{amssymb}
\usepackage{wasysym}
\usepackage{graphicx}
\usepackage{babel}
\usepackage{array}
\usepackage{verbatim}
\usepackage[colorlinks=true, pdfstartview=FitV, linkcolor=blue, citecolor=blue, urlcolor=blue]{hyperref} 
\usepackage{xcolor}
\usepackage{booktabs}

\newcommand{\ee}[1]{\cdot10^{#1}}
\newcommand{\mr}[1]{\mathrm{#1}}
\newcommand{\unit}[1]{\,\mathrm{#1}}

\newcommand{\us}{\,\mu{\rm s}}

\newcommand{\uT}{\,\mu{\rm T}}
\newcommand{\uW}{\,\mu{\rm W}}

\newcommand{\oC}{^\circ{\rm C}}

\newcommand{\Bpk}{B_\mr{pk}}
\newcommand{\sigB}{\sigma_B}
\newcommand{\fs}{f_\mr{s}}
\newcommand{\fseff}{f_\mr{s,eff}}
\newcommand{\Iinfty}{I_\infty}
\newcommand{\Iinftyone}{I_\infty^{\text{(single)}}}

\newcommand{\ms}{m_S}
\newcommand{\NVo}{\mr{NV}^0}
\newcommand{\INVo}{I_{\mr{NV}^0}}
\newcommand{\NVm}{\mr{NV}^-}
\newcommand{\INVm}{I_{\mr{NV}^-}}
\newcommand{\pNVm}{p_{\mr{NV}^-}}
\newcommand{\Psat}{P_\mr{sat}}
\newcommand{\sigRO}{\sigma_\mr{RO}}
\newcommand{\SNR}{\mr{SNR}}

\begin{document}

\title{Ensemble probes for scanning nitrogen-vacancy magnetometry}

\newcommand{\ETH}{Department of Physics, ETH Zurich, Otto Stern Weg 1, 8093 Zurich, Switzerland}
\newcommand{\QZ}{QZabre AG, Neunbrunnenstrasse 50, 8050 Z\"urich, Switzerland}
\newcommand{\QC}{Quantum Center, ETH Z\"urich, 8093 Z\"urich, Switzerland}

\author{L.~Bechelli}
\affiliation{\ETH}
\author{K.~Herb}
\altaffiliation[Present address: ]{JILA, National Institute of Standards and Technology and the University of Colorado, Boulder, Colorado 80309-0440, USA}
\affiliation{\ETH}
\author{T.~Zhu}
\affiliation{\ETH}
\author{J.~Rhensius}
\affiliation{\QZ}
\author{P.~Perrin}
\affiliation{\ETH}
\author{D.~Shi}
\affiliation{\ETH}
\author{C.~L.~Degen}
\email[Corresponding author: ]{degenc@ethz.ch}
\affiliation{\ETH}
\affiliation{\QC}

\begin{abstract}
Scanning probes based on single nitrogen-vacancy (NV) centers in diamond have become a versatile tool for nanoscale magnetic imaging, but their sensitivity and measurement speed are fundamentally limited by the low photon emission rate. Here, we explore diamond scanning tips containing dense NV ensembles as a route to higher signal-to-noise ratio, faster acquisition, and access to spatial-correlation measurements that a single sensor cannot provide. We fabricate a set of multi-NV pillar tips with diameter from $50$ to $450\unit{nm}$, and characterize their photoluminescence, optical saturation behavior, optically detected magnetic resonance contrast, and charge-state ratio. Comparing these ensemble tips to single-NV reference tips and to bulk-crystal ensembles, we find that the nanopillar geometry preserves most of the per-NV photonic advantages of single-NV tips while providing a substantial reduction in photon shot noise. As a demonstration, we use a multi-NV tip to record a single-shot test magnetic field at a bandwidth of approximately $25\unit{kHz}$. We discuss the resulting prospects for high-speed scanning magnetometry in material science and biosensing, as well as the use of multi-NV pillars as a testbed platform for studying interacting and correlated spin ensembles.
\end{abstract}

\date{\today}

\maketitle

\section*{Introduction}

Spin defects in semiconductors, and in particular nitrogen-vacancy (NV) centers in diamond, have become important tools for precision sensing and metrology. Exploiting the principles of quantum mechanics, such sensors can reach very high sensitivities~\cite{barry2020}, while the semiconductor host supports robust room temperature functionality and integration into sensor devices. When spin defects are incorporated into scanning probes~\cite{degen2008apl,balasubramanian2008,maletinsky2012}, they enable simultaneous imaging of sample topography together with stray magnetic or electric fields at high spatial resolution. Such experiments have led to substantial advances in the investigation of nanoscale magnetic textures~\cite{finco2023}, current distributions~\cite{chang2017,ku2020,jenkins2022,palm2024}, superconductivity~\cite{pelliccione2016,thiel2016}, and even ferroelectricity~\cite{huxter2023}. Meanwhile, scanning probes based on spin defects in other host materials, such as SiC tips~\cite{anisimov2018} and hBN nanotubes~\cite{gao2024}, are likewise being actively developed.

The vast majority of scanning-probe experiments to date have relied on single-NV sensors, largely because a single spin is straightforward to characterize and, as an atomic-size point sensor, offers the highest spatial resolution, limited only by its distance to the sample. The comparatively few studies using multi-NV scanning probes~\cite{laraoui2015ncomm,tetienne2016,simon2021,liu2023} have yet to fully exploit the potential benefits of operating many spin sensors in parallel. Spin ensembles confined to nanoscale volumes offer an opportunity to improve measurement speed and sensitivity while retaining spatial resolution below the optical diffraction limit~\cite{kuhn2001}. They also open the door to measurements that are inaccessible to a single sensor altogether, such as imaging spatial correlations in field noise and fluctuations~\cite{rovny2022,ji2024,huxter2025}.
Moreover, at sufficiently high defect densities, inter-spin couplings can become strong enough to support collective spin states, including squeezed states~\cite{wu2025}, with metrological potential beyond the standard quantum limit~\cite{degen2017}. At the same time, ensemble probes come with trade-offs relative to single-NV sensors. Addressing many defects simultaneously greatly increases the photon count rate and hence the sensitivity. However, defects in densely doped layers tend to be of lower quality and, because the signal is averaged over the whole ensemble, the imaging resolution is set by the size of the ensemble.

In this work, we investigate diamond scanning probe tips containing dense ensembles of up to $\sim 10^3$ NV centers.  We characterize the key optical and spin properties of these tips, including photoluminescence (PL) intensity, optically detected magnetic resonance (ODMR) contrast, optical saturation, and $\NVm/\NVo$ charge-state PL ratio, and compare the results to single-NV reference tips fabricated on the same platform.  To demonstrate their advantages for magnetometry, we record a dynamical magnetic test signal at a sampling rate of $409\unit{kHz}$, greatly exceeding the fastest real-time acquisition rates reported for single-NV scanning probes ($\sim 1.25\unit{kHz}$)~\cite{huxter2024thesis} and reaching or surpassing those reported for bulk ensembles ($10 \text{-}  100\unit{kHz}$)~\cite{barry2020,barry2016,schloss2018, xie2020}.

\section*{Experimental}
We fabricate multi-NV diamond tips following the recipe for single-NV tips described in Ref.~\cite{zhu2023}. Three samples are prepared, summarized in Table~\ref{table1}.
Sample~A is a $4.5\times4.5\unit{mm^2}$ pillar array with a fixed tip-end diameter of $D \approx 400\unit{nm}$, sectioned into four segments. Each segment is implanted with a different nitrogen dose ($3\ee{12}$, $1\ee{13}$, $3\ee{13}$, and $1\ee{14}\unit{ions/cm^2}$, respectively). Sample~B is a batch of scanning tips implanted at a fixed dose of $1\ee{13}\unit{ions/cm^2}$ with tip-end diameters ranging between $D=50$ and $450\unit{nm}$; an unpatterned region of this sample serves as a ``bulk'' reference (called sample~D). Sample~C is a conventional single-NV pillar array that serves as a control. The nitrogen implantation energy is $10\unit{keV}$ for samples~A, B and D, giving a peak implantation depth of $\approx 15\unit{nm}$ and straggle $\approx5\unit{nm}$, corresponding to an NV layer thickness of $d\approx10\unit{nm}$~\cite{ziegler2010, yamamoto2013prb2}. The nitrogen implantation energy  of the sample with single-NV pillars (sample C) is $7\unit{keV}$. After implantation, all samples are annealed at $880\unit{\oC}$ for $2\unit{h}$ at $p<10^{-7}\unit{mbar}$, cleaned with a tri-acid and oxygen treatment~\cite{janitz2022}, and structured into nanopillars as described in Ref.~\cite{zhu2023}.
Measurements are performed on a home-built confocal microscope. The NV centers are excited by a green laser ($521\unit{nm}$) focused through an objective with a numerical aperture of $\mr{NA}=0.75$. The PL is collected through the same objective, separated from the excitation light by a dichroic mirror with a cut-off wavelength of $650\unit{nm}$, coupled into a multimode optical fiber and detected with an avalanche photodiode (APD).

\begin{table*}
    \centering
    \renewcommand{\arraystretch}{1.3}
    \setlength{\tabcolsep}{8pt}
    \begin{tabular}{l l l l l}
    \toprule
    Parameter & Sample A & Sample B & \begin{tabular}[t]{@{}l@{}}Sample C (Reference)\end{tabular} & \begin{tabular}[t]{@{}l@{}}Sample D (Reference)\end{tabular} \\
    \midrule
    Type & Multi-NV pillar array & Multi-NV scanning tips & Single-NV pillar array & Bulk crystal \\
    Impl. dose & $0.3 \text{-} 10 \cdot 10^{13}\unit{ions/cm^2}$ & $1 \cdot 10^{13}\unit{ions/cm^2}$ & $3 \cdot 10^{10}\unit{ions/cm^2}$ & $1 \cdot 10^{13}\unit{ions/cm^2}$ \\
    Impl. energy & $10\,\text{keV}$ & $10\,\text{keV}$ & $7\,\text{keV}$ & $10\,\text{keV}$ \\
    Tip diameter & $400\,\text{nm}$ & $50 \text{-} 450\,\text{nm}$ & $400\,\text{nm}$ & no tips \\
    \bottomrule
    \end{tabular}
    \caption{Overview of the samples used in this study and their fabrication parameters.}
    \label{table1}
\end{table*}

\section*{Results}

\subsection*{Implantation-dose dependence}

\begin{figure}
	\includegraphics[width=0.99\columnwidth]{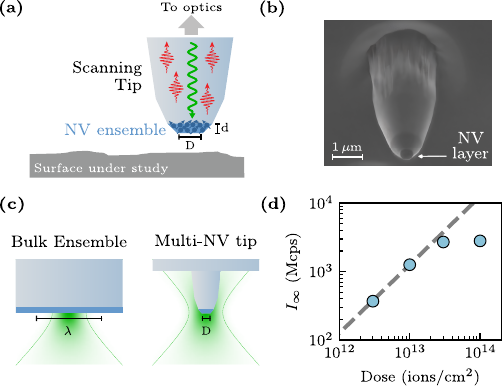}
	\caption{
		(a) Geometry of a multi-NV probe tip. $D$ is the tip apex diameter and $d$ is the approximate thickness of the NV layer.
		(b) Scanning electron micrograph of a representative tip.
        (c) For bulk ensembles, the imaging resolution is determined by the optical diffraction limit ($\sim\lambda$) while for scanning probes, the imaging resolution is set by the tip diameter~$D$.
		(d) Photoluminescence count rate $\Iinfty$ versus nitrogen implantation dose for a $D=400\unit{nm}$ tip (Sample A). Saturation occurs at approximately $2\ee{13}\unit{ions/cm^2}$, corresponding to $[N]\sim 90\unit{ppm}$.
	}
	\label{fig1}
\end{figure}

Fig.~\ref{fig1}(d) shows an initial characterization of the PL intensity $\Iinfty$ as a function of implantation dose for sample~A. We determine $\Iinfty$ by recording an optical saturation curve and extrapolating to $P\rightarrow\infty$ using a saturation fit, see Eq.~(\ref{eq:saturation})~\cite{zhu2023}. The PL clearly saturates once the dose exceeds $\sim 2\ee{13}\unit{ions/cm^2}$, reaching $\Iinfty\sim 3000\unit{Mcps}$ (million photon counts per second). Comparing this value to the emission of an average single NV ($\Iinftyone\sim 1.5\unit{Mcps}$) suggests roughly $N\sim 2000$ contributing NV centers. Given a tip diameter of $400\unit{nm}$ and the implantation profile discussed above, an implantation dose of $2\ee{13}\unit{ions/cm^2}$ corresponds to a maximum nitrogen concentration of $\sim 90\unit{ppm}$ and $N\sim2000$ corresponds to a NV concentration of $\sim 7\unit{ppm}$. Hence the nitrogen-to-NV conversion efficiency is estimated to be roughly $5\text{-}10\%$, consistent with previous measurements performed in a related study~\cite{bechelli2026scc}. At the implantation dose of sample~B of $1\ee{13}\unit{ions/cm^2}$, the expected NV density is $\sim 3.5\unit{ppm}$.

\subsection*{Tip-diameter dependence}

\begin{figure*}
	\includegraphics[width=0.99\textwidth]{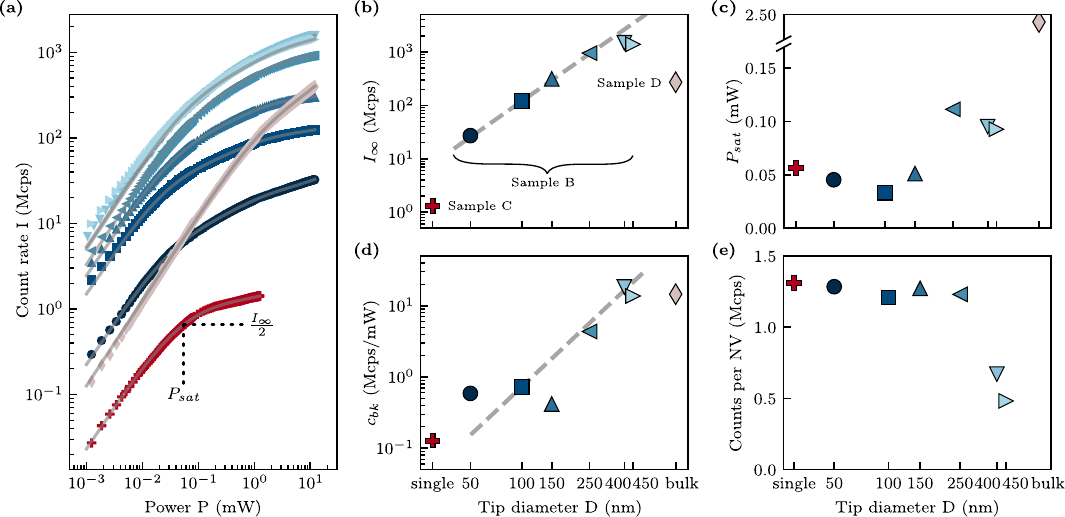}
	\caption{
		(a) Optical saturation curves $I(P)$ for tips with $D=50$--$450\unit{nm}$ (blue). Curves for a single-NV tip (red) and a bulk crystal (pinkish gray) are shown for comparison.  $\Psat$ is the saturation power and $\Iinfty$ the saturation counts, see Eq.~(\ref{eq:saturation}).
		(b-d) Saturation counts $\Iinfty$, saturation power $\Psat$ and background counts $c_{bk}$ extracted from the curves in (a) by fitting to Eq.~(\ref{eq:saturation}). The gray dashed lines in (b) and (d) indicate a $D^{\alpha}$ scaling, where $\alpha=2.24\pm0.04$ is obtained by fitting the first four data points of $\Iinfty$ for Sample B.
        (e) Saturation counts per NV center, $\Iinfty/N$, where the number of NV centers in the tip, $N$, is estimated from the known implantation dose and a conversion efficiency of $5\%$.
	}
	\label{fig2}
\end{figure*}

We next examine how the optical and spin properties depend on tip diameter (sample~B).
Fig.~\ref{fig2}(a--c) presents the key optical parameters, including the PL intensity $\Iinfty$ and the optical saturation power $\Psat$. We find that $\Iinfty$ grows approximately as $D^{\alpha}$ with $\alpha=2.24\pm0.04$, slightly faster than expected from the active tip volume ($D^2$), probably due to the diameter-dependent collection efficiency~\cite{zhu2023} and possibly edge effects.  Above $D\gtrsim 250\unit{nm}$, the PL intensity begins to saturate as the tip diameter approaches the optical diffraction limit ($\sim350\unit{nm}$) and the tip illumination becomes inhomogeneous~\cite{bechelli2026scc}.
The data also suggest that the tip enhances the collection efficiency by a factor of five relative to the bulk ensemble, consistent with expectations for a single-NV diamond tip~\cite{zhu2022}. In addition, the tip geometry reduces the optical power density required to reach saturation by roughly an order of magnitude [Fig.~\ref{fig2}(c)]: even the largest tip ($D= 450\unit{nm}$) saturates below $150\unit{\uW}$ of input power, compared to $\approx2.5\unit{mW}$ for the bulk ensemble.

Measurements of the $\NVm$ versus $\NVo$ charge-state photoluminescence $\INVm$ and $\INVo$ are collected in Fig.~\ref{fig3}(a). The $\NVm$ PL fraction, defined by $\pNVm=\INVm/(\INVm+\INVo)$, is extracted from the emission spectrum (inset) using the method described in Ref.~\cite{audecraik2020}.
Notably, we find that the smallest tips exhibit a substantially lower $\NVm$ PL fraction ($\pNVm\approx 30\%$, compared to $\approx 60\%$ for larger tips). A plausible explanation is a surface effect, whereby NV centers closer to the side surface of the pillar are more likely to reside in the $\NVo$ state~\cite{bluvstein2019}.
The $\NVm$ PL fractions for the larger tips ($D\gtrsim 150\unit{nm}$) are similar to those of the single-NV and bulk reference samples (samples~C and D). 

Fig.~\ref{fig3}(b) shows the ODMR contrast $C$ of the multi-NV tips together with the reference samples. The ODMR contrast is measured via Rabi oscillations on the $\ms=0 \leftrightarrow \ms=-1$ transition of the $[111]$ subset, with the microwave antenna and light polarization optimized for that transition~\cite{bechelli2026scc}.
Consistent with the inhomogeneous-illumination effect described above, the contrast decreases from $C\approx10\%$ for the smallest tip ($50\unit{nm}$ diameter) to $C\approx 6\%$ for the largest tip ($450\unit{nm}$ diameter).  Nevertheless, even for the largest tip, the contrast remains above the value of $C\approx 5\%$ measured for the bulk ensemble.  In a related study~\cite{bechelli2026scc}, we show that the contrast of the multi-NV tips can be boosted to $C=18\text{-}23\%$ using charge-state control techniques, reaching contrast figures within the typical range of single-NV tips [Fig.~\ref{fig3}(b)].

To compare the performance of the various tips, we compute the photon-shot-noise-limited readout noise, $\sigRO$, serving as the figure of merit.
We define the readout noise by~\cite{barry2020}
\begin{equation}
	\sigRO=\sqrt{1+2\frac{\alpha_0+\alpha_1}{(\alpha_0-\alpha_1)^2}}\sim \frac{2}{C\sqrt{\alpha_0}} \ ,
\end{equation}
where $\alpha_0$ and $\alpha_1$ are the number of photons detected when the spin is initialized in the $\ms=0$ and $\ms=\pm1$ spin states, respectively.
Because $\alpha_0$ and $\alpha_1$ are proportional to the number of NV centers $N$ in the tip, the readout noise is expected to scale as $\sigRO\propto1/\sqrt{N}$.
This scaling is well captured by the data in Fig.~\ref{fig3}(c), which compares a high-contrast single NV to the multi-NV tips: the first three data points follow the $1/\sqrt{N}\propto1/D$ trend (gray dashed line), after which the readout noise begins to saturate.  The saturation reflects the drop in contrast [Fig.~\ref{fig3}(b)] and the saturation of the photon count rate for the largest diameters [Fig.~\ref{fig2}(b)]. For the single-NV reference we chose a tip near the 90th percentile of the contrast distribution [Fig.~\ref{fig3}(b)], such that the improvements quoted below are conservative.

\subsection*{High-speed signal detection}

\begin{figure}
	\includegraphics[width=0.99\columnwidth]{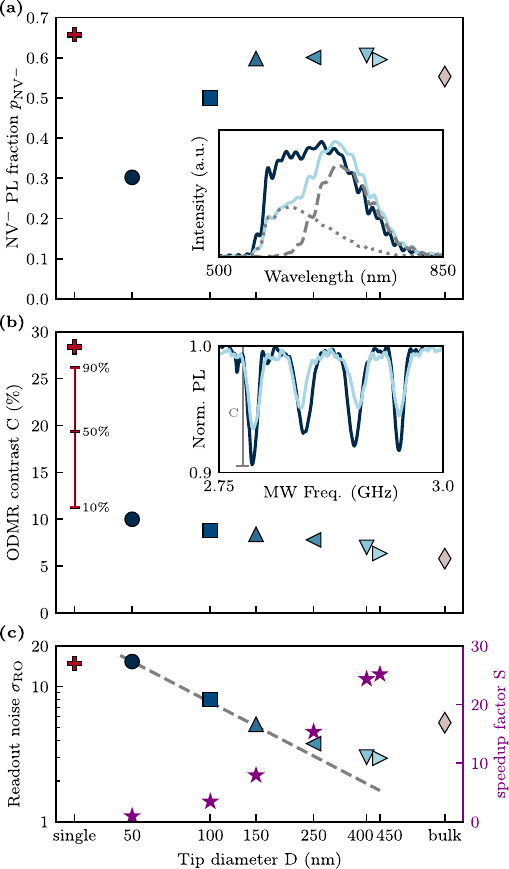}
	\caption{
        (a) Photoluminescence charge ratio $\pNVm=\INVm/(\INVm+\INVo)$ for different samples and tip diameters.
        The inset shows representative spectra used to extract the charge ratio for tips with $D=50\unit{nm}$ (dark blue) and $D=450\unit{nm}$ (light blue). In gray are denoted the relative contributions of $\NVo$ (dots) and $\NVm$ (lines) for $D=450\unit{nm}$.
		(b) Spin contrast $C$ for the different samples as a function of tip diameter. Contrast is measured via pulsed-ODMR on one transition at a $3\unit{mT}$ bias field, using the laser power that minimizes readout noise rather than the one that maximizes contrast. The red cross is the single-NV tip used for comparison; the red bar indicates the 10th, 50th and 90th percentiles of the contrast measured on a batch of single-NV pillars fabricated with the same process. The inset shows representative pulsed-ODMR spectra for tips with $D=50\unit{nm}$ (dark blue) and $D=450\unit{nm}$ (light blue).
        (c) Best readout noise for the different samples. The gray dashed line shows the expected $1/D$ scaling. The larger tips deviate from the expected scaling because of the saturation of the photon counts and the reduced contrast. In purple it is shown the speedup factor of the multi-NV tips compared to the single NV tip.
	}
	\label{fig3}
\end{figure}

The low readout noise of multi-NV tips can be exploited for fast, real-time measurements.  Keeping the signal-to-noise ratio (SNR) constant, the integration time is proportional to the square of $\sigRO$.  This defines a speedup factor $S$, given by the squared ratio of the single-NV and multi-NV readout noise,
\begin{equation}
	S = \left(\frac{\sigma_\mr{RO}^\mr{(single)}}{\sigma_\mr{RO}^\mr{(multi)}}\right )^2
	\sim \frac{\alpha^\mr{(multi)}}{\alpha^\mr{(single)}}
	  \left( \frac{C^\mr{(multi)}}{C^\mr{(single)}} \right)^2
\end{equation}
indicating how much a measurement can be accelerated while maintaining a given SNR. Shown in Fig.~\ref{fig3}(c), the speedup factor reaches values of $S>20$ for the two tips with the largest diameters $D=400\text{-}450\unit{nm}$.

\begin{figure}
	\includegraphics[width=0.99\columnwidth]{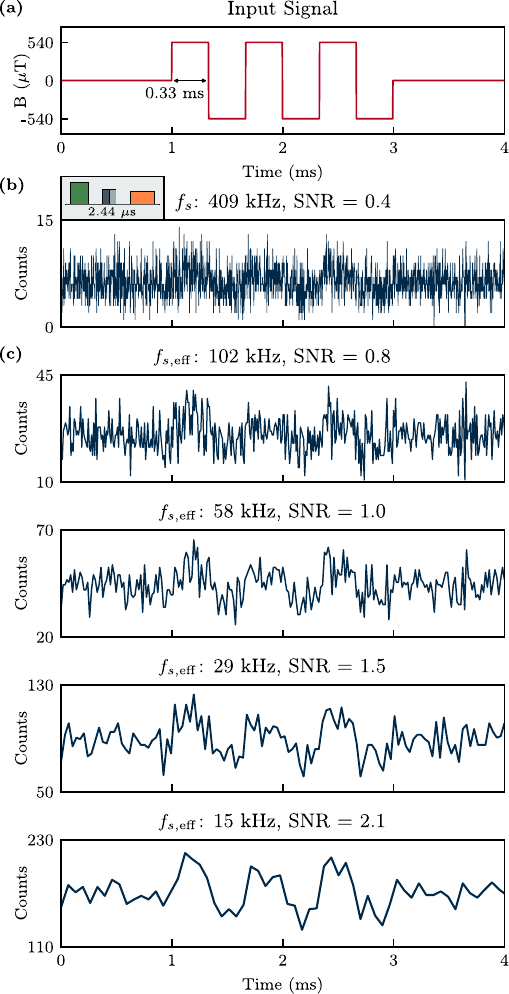}
	\caption{
        Demonstration of real-time dynamical magnetometry.
		(a) Input current applied to the microwave antenna generating a square-wave signal with amplitude $\pm 539\unit{\uT}$ at the NV location.
        (b) Detected signal obtained by sampling with a Ramsey-type sequence (inset) and a dwell time of $2.44\unit{\mu s}$, corresponding to a sampling rate $\fs = 409\unit{kHz}$.  The SNR is defined by the peak signal divided by the standard deviation (see text).
        (c) Sub-sampled versions of (b) by summing of adjacent data points. 
	}
	\label{fig4}
\end{figure}

To demonstrate this speedup experimentally, we use the multi-NV tips to detect a fast, transient magnetic signal in real-time.  The signal is produced by passing a current through a nearby bond wire reaching a peak amplitude of $\Bpk \approx 540\unit{\uT}$ at the NV center's location.  Fig.~\ref{fig4}(a) shows the input signal, a burst of three repetitions of a square wave with a period of $0.67\unit{ms}$ and amplitude $\pm\Bpk$.

We sample the transient magnetic signal using a Ramsey sequence with a total sequence duration of $2.44\unit{\us}$ (see Inset to Fig.~\ref{fig4}(b) and Appendix~\ref{sec:app_high-speed}), corresponding to a sampling rate of $\fs = 409\unit{kHz}$.  Fig.~\ref{fig4}(b) shows the measured signal sampled at $409\unit{kHz}$. Although the output signal is very noisy, the square wave input remains clearly visible.  To improve the SNR, we sum over adjacent data-points to create sub-sampled versions with lower effective sampling rate $\fseff$, as shown in Fig.~\ref{fig4}(c).  Defining the SNR by the peak signal divided by standard deviation of the noise $\sigB$, $\SNR = \Bpk/\sigB$, we find that unit SNR is reached for $\fseff \approx 58\unit{kHz}$.  This corresponds to a 3~dB bandwidth of $\fseff\cdot 0.44 \approx 25\unit{kHz}$ (see Fig.~\ref{app_fig1}).  This measurement bandwidth is over an order of magnitude larger than the fastest reported sampling rates for single NV tips of $\sim 1.25\unit{kHz}$ \cite{huxter2024thesis}.  More sophisticated filtering could extend this bandwidth, for example by applying a Hann window~\cite{blackman1958} instead of a simple boxcar average (see Appendix~\ref{sec:app_high-speed}), or by exploiting prior knowledge of the expected signal shape. Ultimately, the sampling rate is limited by the optical cycling rate of the NV center, since the spin initialization and readout rely on the metastable singlet state with a lifetime of a few hundred nanoseconds~\cite{acosta2010prb, robledo2011}, restricting $\fs$ to the low-MHz range.

\section*{Discussion and Outlook}

In summary, we present fabrication of nanoscale diamond tips containing dense ensembles of NV centers with up to $\sim 10^3$ spins.  We show that although the per-NV metrics for optical spin readout, namely the ODMR contrast, are lower compared to single-NV tips, multi-NV tips outperform single-NV tips in terms of optical readout noise thanks to their much higher photon flux.  Further, the small tip diameter allows preserving a high spatial resolution for scanning probe imaging well below the optical diffraction limit.

One promising application of multi-NV tips is high-speed magnetometry with sub-millisecond dwell times.  In materials research, for example, this capability will support tracking of domain-wall motion~\cite{singh2010}, direct detection of magnetic noise~\cite{vourna2026} and more generally, high-speed scanning probe microscopy for fast characterization and device metrology~\cite{welter2023}. In biomagnetic sensing, the enhanced bandwidth is promising for a variety of phenomena that unfold on fast timescales, including detection of neural activity~\cite{barry2016} and possibly ion channels in living cells~\cite{sigworth1980, hall2010}.

In addition, the multi-NV tips form a promising platform for studying many-body spin interactions in dense ensembles~\cite{hughes2024}, where efficient optical excitation and detection are essential.
As demonstrated in a related study~\cite{bechelli2026scc}, the multi-NV platform can be combined with spin-to-charge conversion~\cite{hopper2018} or other spin-logic readout schemes~\cite{maier2026} to enable readout near or at the spin-projection-noise limit.  Further combination with spin squeezing or amplification could allow sensing beyond the standard quantum limit~\cite{wu2025, gao2025}.
To enable these applications, the coherence properties of NV ensembles should be improved. 
Our present multi-NV tips show relatively short spin coherence times ($T_2^\ast=150\text{-}250\unit{ns}$, $T_2=3.0\text{-}3.6\unit{\us}$), consistent with decoherence limited by the bath of substitutional nitrogen spins at this implantation density~\cite{bauch2018,bauch2020}.

The coherence times could be significantly extended using improved spin control~\cite{bauch2018, bluvstein2019, zhou2020prx} or by fabricating tips from delta-doped and isotopically purified diamond starting material~\cite{kim2025}.
Implementing these approaches could enable the multi-NV tips to reach an order-of-magnitude improvement in magnetic field sensitivity while preserving the advantages of the nanoscale probe geometry, namely an efficient optical excitation and readout and a nanoscale spatial resolution required for scanning magnetometry.

\begin{acknowledgments}
	The authors thank K. Kim, G. Puebla-Hellmann, L. V\"olker and T. H\"achler for helpful discussions and assistance with the setup. This work has been supported by Swiss National Science Foundation (SNSF) through Grant No. 200020 212051/1 and No. CRSII-222812, and by the State Secretariat for Education, Research, and Innovation (SERI) through Grant No. UeM019-8, 215927.  J.~Rhensius declares being a co-founder and co-owner of QZabre AG whose business is nanoscale magnetic microscopy.
\end{acknowledgments}

\appendix

\section{Optical measurements}

Saturation curves are obtained by measuring the photoluminescence (PL) intensity $I$ as a function of the excitation laser power $P$ and fitting the data using a double saturation curve~\cite{zhu2023}
\begin{equation}
	I(P) = \sum_{i=1,2} I_{\infty,i} \frac{P}{P+P_{\text{sat},i}} + c_\mathrm{bk} P
	\label{eq:saturation}
\end{equation}
The first term describes the saturated NV photoluminescence and the second term ($c_\mathrm{bk}P$) accounts for a background signal that increases linearly with the laser power. Here, $P_{\text{sat},i}$ is the saturation power and $I_{\infty,i}$ is the asymptotic PL intensity for the $i$th group of NV orientations. The two terms in the sum account for the different projections of the linearly polarized excitation field onto the dipole planes of the four crystallographic NV orientations. The laser polarization is chosen to maximize the excitation of two orientations ($i=1$) while minimizing that of the other two ($i=2$). The saturation powers reported in Fig.~\ref{fig2} correspond to $P_{\text{sat},1}$, whereas the saturation count rates quoted in the main text are given by the total asymptotic PL intensity, $I_{\infty,1}+I_{\infty,2}$. The measurements were performed using a single photon detector (APD) with calibrated absorptive neutral density filters to reduce the PL intensity below the saturation of the APD.

\section{Methods for high-speed signal detection}
\label{sec:app_high-speed}

High-speed signal detection was performed using the largest diamond tip $D=450\unit{nm}$. A bias magnetic field of $4\unit{mT}$ was aligned such that its projection was identical along all four NV orientations. The microwave antenna was positioned to ensure that all NV orientations experienced the same Rabi frequency.

To manage the high photon count rate, the fluorescence was detected using four fiber-coupled avalanche photodiodes (two COUNT modules from Laser Components and two Excelitas APDs), together with one free-space beam splitter and two 1-to-2 fiber splitters. During the readout pulse, a total count rate of approximately $12\unit{Mcps}$ was recorded. This operating point was chosen to avoid saturation effects in the APDs. Although higher count rates would improve the SNR, detector saturation prevented operation at higher photon flux. The SNR was determined by fitting the measured signal to the known input waveform. It is defined as the ratio of the fitted signal amplitude to the standard deviation of the fit residuals.

The $1.5\unit{kHz}$ square-wave test signal was generated by a signal generator and applied through the same microwave antenna used for NV spin control. Signal detection was performed using a standard Ramsey sequence.
The Ramsey sequence consisted of two $13\unit{ns}$ $\pi/2$-pulses and zero free-precession time~\cite{herb2024, herb2025}. The corresponding field strength is $B=1/(4\gamma\tau\epsilon)=539\unit{\uT}$, where $\gamma=28\unit{MHz/mT}$, $\tau=26\unit{ns}$, and $\epsilon=0.637$ is a correction factor accounting for phase accumulation that only occurs during the $\pi/2$-pulses. The initialization pulse using green laser lasted approximately $1\unit{\us}$, while the readout pulse was approximately $0.5\unit{\us}$.  The total sequence duration was
$2.44\unit{\us}$.

Two different readout schemes were investigated: one using only the green laser for both initialization and readout, and another using the green laser for initialization and an orange laser for readout. The primary limitation of the all-green scheme is that the analog modulation of the green laser is not sufficiently fast to independently optimize the initialization and readout powers. Introducing the orange readout laser provides a small improvement in the readout noise while, more importantly, allowing the initialization and readout powers to be optimized independently. As a result of the different optimal pulse parameters and the additional delay associated with activating the orange laser, the Ramsey sequence using only the green laser is slightly shorter ($2.04\unit{\us}$) than the sequence using orange readout ($2.44\unit{\us}$). 

\begin{figure}
\vspace{0.5cm}
	\includegraphics[width=0.99\columnwidth]{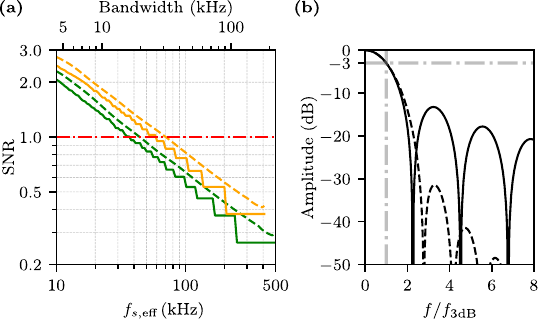}
	\caption{
        Performance of the real-time sensing protocol for different readout schemes and averaging windows. 
        (a) Signal-to-noise ratio (SNR) as a function of the effective sampling frequency for the all-green readout scheme (green) and the green-initialization/orange-readout scheme (orange). Solid lines correspond to simple averaging (boxcar window), while dashed lines show the results obtained using a Hann window.
        (b) Frequency response of the boxcar (solid) and Hann (dashed) windows, illustrating the suppression of high-frequency side lobes achieved with the Hann window while maintaining a comparable main-lobe bandwidth.
	}
	\label{app_fig1}
\end{figure}

Fig.~\ref{app_fig1}(a) compares the SNR obtained with the two readout schemes as a function of the effective sampling frequency. The green and orange curves correspond to the all-green and green-plus-orange readout schemes, respectively. For each method, the SNR is evaluated using both simple averaging (boxcar window, solid lines) and a Hann window (dashed lines). Applying the Hann window improves the SNR, resulting in a higher detection bandwidth, defined as the frequency at which the response decreases by $3\unit{dB}$ (see Fig.~\ref{app_fig1}). This improvement arises because the Hann window (black dashed line) suppresses the high-frequency side lobes compared to the boxcar window (black, solid line) while largely preserving the main lobe of the frequency response (therefore the bandwidth).

%

\end{document}